\documentclass[%
reprint,
superscriptaddress,
amsmath,
amssymb,
aps,
prl
]{revtex4-2}

\usepackage{mathtools}
\usepackage{color}
\usepackage{graphicx}
\usepackage[colorlinks=true,allcolors=blue]{hyperref}%
\usepackage{newtxtext,newtxmath}

\usepackage{blindtext}

\newcommand{\Eq}{Eq.\,\,}
\newcommand{\Fig}{Fig.\,\,}
\newcommand{\Eqs}{Eqs.\,\,}

\newcommand{\blue}[1]{{\color{blue}#1}} % suggested to be reviewed
\begin{document}

    %%\preprint{AIP/123-QED}
    
    \title[]{How Coupling Symmetry Shapes Collective Dynamics in Phase Variables}

    \author{Albert von Kenne}
    \email{albert.vonkenne@ovgu.de}
    \affiliation{Physikalisch-Technische Bundesanstalt, 10587 Berlin, \emph{Germany}.}  
    \affiliation{Otto-von-Guericke-Universität, 39106 Magdeburg, \emph{Germany}.} 
    
    \author{Benjamin M. Friedrich}
    % \email{benjamin.m.friedrich@tu-dresden.de}
    \affiliation{TU Dresden, 01062 Dresden, \emph{Germany}.} 

    \author{Oleh E. Omel'chenko}
    % \email{omelchenko@uni-potsdam.de}
    \affiliation{Universität Potsdam, 14476 Potsdam, \emph{Germany}.} 
    
    \author{Markus B\"{a}r}
    \email{markus.baer@ptb.de}
    \affiliation{Physikalisch-Technische Bundesanstalt, 10587 Berlin, \emph{Germany}.}  
    \affiliation{TU Berlin, 10623 Berlin, \emph{Germany}.} 
    
    \date{\today} 
    
\begin{abstract}
We show that nonreciprocal couplings between phase variables decompose into two fundamental parts defined
by action–reaction and equal–action symmetry, respectively. The former part drives relaxation towards ordered
patterns, whereas the latter injects nonequilibrium activity, manifested in frequency dispersion and the creation of topological
defects. We describe an order–disorder transition through qualitatively different regimes of defect
dynamics with increasing nonreciprocity. This transition is independent of the underlying pattern selected
by the spatial reflection symmetry of the coupling.
\end{abstract} % 601/600 characters
 
\maketitle 

\paragraph{Introduction.}

Collections of simple dynamic units can exhibit complex collective behaviors due to self-organization. Remarkably, these behaviors are often explained by simple principles. Here, we present such principles for systems with cyclic degrees of freedom, known as phase variables \cite{pikovsky2001synchronization,kuramoto2026half}. Generically, the dynamics of phase variables
    \begin{equation} \label{eq: phase_dynamics}
        \dot\varphi_A(t) = \omega_A + \sum_{B \neq A} F[\mathbf{x}_{B}-\mathbf{x}_{A},\varphi_{B}(t)-\varphi_{A}(t)] +\eta_A(t),
    \end{equation}
include an intrinsic frequency $\omega_A$, noise $\eta_A(t)$, and pairwise couplings $F$ between the cyclic phases $\varphi(t)$ at positions $\mathbf{x}$.

Examples of such phase dynamics include the $XY$ model of spin ordering ($\omega_A = 0$) in thermodynamic equilibrium \cite{kosterlitz1974critical} and the Kuramoto model of synchronization ($\eta_A = 0$), which is widely employed to describe nonequilibrium phenomena, e.g., dynamical quorum sensing \cite{DeMODS2008,TayTWHS2009},
circadian clocks \cite{YamIMOYKO2003,GutNKEMFHJKKHG2025},
and brain disorders \cite{UhlS2006,LehBHKRSW2009}. Each model exhibits states of homogeneous phase order: quasi-long-range orientational order with bound defect pairs in the $XY$ model \cite{kosterlitz1973ordering,kosterlitz1974critical} and coherent oscillations in the Kuramoto model \cite{kuramoto1975self,kuramoto1984chemical,acebron2005kuramoto}. 

Phase dynamics also describes pattern formation of oscillators far from equilibrium, e.g., traveling waves, rotating spirals, and chimera states in biological \cite{ermentrout2001traveling,breakspear2010generative,brumley2012hydrodynamic,gilpin2020multiscale,ringers2023novel}, chemical \cite{totz2018spiral,PatK2021,HauTK2021}, optical \cite{pando2024synchronization}, and optomechanical \cite{heinrich2011collective} systems. These phenomena are often well captured by deterministic dynamics ($\eta_A=0$) of identical units ($\omega_A=\omega_0$), with the selected patterns controlled by the spatial coupling architecture \cite{wiley2006size,quillen2023robust,ermentrout2026nonlocal}. A framework is given by spatially extended Kuramoto–Sakaguchi (KS) models, which exhibit ordered, partially ordered, and irregular collective dynamics \cite{sakaguchi1988mutual,kuramoto2002coexistence,uchida2010synchronization,tonjes2010synchronization}.

The symmetry of the phase coupling $F$ distinguishes these models. In the $XY$ and Kuramoto models, $F$ is reciprocal; it obeys action--reaction symmetry. Thus, the deterministic force $\sum F$ is derived from a scalar potential \cite{fruchart2021non}. However, in KS models, reciprocity is violated, and $\sum F$ cannot be derived from a scalar potential \cite{sakaguchi1988mutual}. These nonreciprocal interactions induce activity and drive the system out of equilibrium \cite{loos2020irreversibility}. By contrast, heterogeneous frequencies $\omega_A$ provide a nonequilibrium drive in the Kuramoto model \cite{gupta2014kuramoto}.

Here, we consider a deterministic version of \Eq \eqref{eq: phase_dynamics}, where identical units with $\omega_A = 0$ \footnote{For identical units with $\omega_A=\omega_0$ the intrinsic frequency $\omega_0$ is dynamically insignificant. It is removed from the governing equations in the frame of reference defined by $\varphi' = \varphi - \omega_0 t$.} have generic nonreciprocal couplings $F$. We show that the coupling term $\sum F$ naturally decomposes into a sum of \textit{reciprocal} and \textit{antireciprocal} parts that are defined by action--reaction and equal--action symmetry, respectively. This decomposition is of great utility
for the qualitative understanding of \Eq \eqref{eq: phase_dynamics}. In particular, purely reciprocal couplings describe phase ordering by gradient dynamics towards local minima of a scalar potential. In contrast, purely antireciprocal couplings drive activity through divergence-free dynamics. Even in the nonreciprocal case that mixes both of these dynamics, the decomposition provides a simple explanation for plane wave patterns, whose linear growth rates and frequencies are determined separately
by the reciprocal and antireciprocal coupling parts.

We also reveal the pattern selection rules that are determined by the spatial reflection symmetry of $F$.
This symmetry imposes structural constraints on the reciprocal and antireciprocal coupling parts
and, thus, controls whether the patterns emerging in the system have a preferred direction, as in traveling waves,
or are isotropic, as in rotating spirals. 

Finally, we show that reciprocal and antireciprocal couplings create opposite defect dynamics; the former leads to defect annihilation, whereas the latter drives their creation. The nonreciprocal regime exhibits a transition between a strongly ordered state and a partially disordered state with fluctuating defect number, regardless of the details of the spatial coupling architecture. Our work unravels the link between a rich variety of collective dynamics on one hand and the symmetries of the underlying physical processes on the other hand. 

\paragraph{Reciprocal, antireciprocal and nonreciprocal couplings.} 

The phase coupling $F(\mathbf{x}_{B}-\mathbf{x}_{A},\varphi_{B}-\varphi_{A})$ describes the effect that a source $B$ has on a receiver $A$. The exchange operator
\begin{equation} \label{eq: exchange}
    \mathcal{E}:(A,B) \mapsto (B,A) ,
\end{equation}
with $\mathcal{E}^\pm = ( 1 \pm \mathcal{E})/2$ defines two fundamental coupling parts: a \textit{reciprocal} part $F^- = \mathcal{E}^-F$ causing equal and opposite effects $\mathcal{E}F^- = -F^-$ and an \textit{antireciprocal} part $F^+ = \mathcal{E}^+F$ causing equal effects $\mathcal{E}F^+ = F^+$. In the general case, we have $F = F^- + F^+$ with $\mathcal{E} F \neq F$. Then, $F$ is neither reciprocal nor antireciprocal and we call it \textit{nonreciprocal}.

$XY$ spin interactions are reciprocal \cite{kosterlitz2016kosterlitz}. In contrast, biological oscillators  that interact through viscous fluids have antireciprocal couplings \cite{Lenz2006}, unless specific mechanisms \cite{Vilfan.Julicher2006,niedermayer2008synchronization,uchida2011generic,friedrich2012flagellar,Theers.Winkler2013,von2025synchronization} break the exchange symmetry enforced by the reciprocal theorem for high-viscosity fluids \cite{masoud2019reciprocal}. Phase reduction of coupled nonlinear systems near a Hopf bifurcation generically yields nonreciprocal couplings \cite{kuramoto1984chemical,KurN2019,PieD2019}.  

\paragraph{Configuration dynamics.}

Reciprocity is crucial in structuring the phase space. Roughly speaking, the dynamics $\dot{\boldsymbol{\varphi}}=\mathbf{f}(\boldsymbol{\varphi})$ of the phase configuration $\boldsymbol{\varphi} = (\varphi_A)$ exhibits a Helmholtz decomposition
    \begin{equation} \label{eq: helmholtz}
         \mathbf{f}(\boldsymbol{\varphi})= - \nabla V(\boldsymbol{\varphi}) + \nabla \cdot \mathbf{W}(\boldsymbol{\varphi}) .
    \end{equation}
Here, the scalar potential $V$ is associated with the reciprocal coupling part $F^-$, while the matrix potential $\mathbf{W}=-\mathbf{W}^T$ is associated with the antireciprocal part $F^+$. A reciprocal coupling ($\mathbf{W}=\mathbf{0}$) represents a gradient flow towards a minimum of $V$. In contrast, the matrix potential $\mathbf{W}$ determines a divergence-free flow $\nabla \cdot (\nabla \cdot \mathbf{W}) = 0$. This prohibits ordinary attractors in the phase space for antireciprocal coupling ($V=0$). We derive these facts in End Matter {\color{blue} A}.
 
\paragraph{Linear stability of plane wave patterns.}
    
The decomposition above manifests itself in the dynamics of plane wave patterns. Here, we consider a two-dimensional triangular lattice $\Lambda = \{ \mathbf{A} \mathbf{m} : \mathbf{m}\in\mathbb{Z}^2 \}$, defined by $\mathbf{a}_1 = (1,0)^T$ and $\mathbf{a}_2 = (1/2,\sqrt{3}/2)^T$ through the matrix $\mathbf{A} = \left[ \mathbf{a}_1,\mathbf{a}_2\right]$.
Then, plane wave patterns are given by $\varphi_A (t) = \omega(\mathbf{k})t - \mathbf{k} \cdot \mathbf{x}_A$ with $\mathbf{x}_A \in \Lambda$ and a wave vector $\mathbf{k}$ from the Brillouin zone of the reciprocal lattice. 

Through standard calculations, we establish the role of reciprocity in plane wave patterns; see End Matter {\color{blue} B}. Antireciprocal coupling parts cause activity, resulting in the dispersion relation
\begin{equation} \label{eq: dispersion}
    \omega(\mathbf{k}) = \sum_{\mathbf{x}'\in\Lambda'} F^+(\mathbf{x}',-\mathbf{k}\cdot\mathbf{x}') 
\end{equation}
with $\Lambda' = \Lambda \setminus \{\mathbf{0}\}$, corresponding to a traveling wave with wave vector $\mathbf{k}$ and frequency $\omega(\mathbf{k})$.  In contrast, a reciprocal coupling with $F^+=0$ creates a static pattern with $\omega = 0$. 

We obtain the linear stability of these waves using Fourier modes
$\propto e^{\lambda t} e^{i\mathbf{q}\cdot \mathbf{x}}$
with wave vectors $\mathbf{q}$ that perturb the pattern with wave vector $\mathbf{k}$. The complex number $\lambda = \lambda_- + i\lambda_+$ describes frequency and rate of exponential growth. In particular, the linear growth rate is determined solely by the reciprocal coupling part $F^-$:
\begin{align} \label{eq: linear_growth_rate}
    \lambda_-(\mathbf{k},\mathbf{q}) = \sum_{\mathbf{x}'\in\Lambda'} \partial_\psi F^-(\mathbf{x}',\psi)|_{\psi = -\mathbf{k}\cdot\mathbf{x}'} \left[ \cos(\mathbf{q}\cdot\mathbf{x}') - 1 \right].
\end{align}
The pattern with a wave vector $\mathbf{k}$ is stable if $\lambda_- < 0$ for all $\mathbf{q}$. Because \Eq\eqref{eq: phase_dynamics} is phase-shift invariant, the Goldstone mode with $\mathbf{q} = \mathbf{0}$ is always neutrally stable. Moreover, if $F^- = 0$, all waves are neutrally stable. Below, we evaluate Eq.~\eqref{eq: linear_growth_rate} using Fourier transforms on a triangular lattice $\Lambda$ with $N = 257 \times 257$ sites, as described in the Supplemental Material (SM,  \cite{supplemental}). However, Eqs.~\eqref{eq: dispersion} and \eqref{eq: linear_growth_rate} also hold for arbitrary regular Bravais lattices; see End Matter {\color{blue}B}.
    
\paragraph{Isotropic and anisotropic couplings.} 
In many cases, the coupling $F$ in \Eq \eqref{eq: phase_dynamics} 
exhibits spatial symmetry, which imposes constraints on the structure of $F^\pm$. 
This symmetry is associated with the spatial exchange operator 
\begin{equation} \label{eq: postion}
    \mathcal{P}:(\mathbf{x}_A,\mathbf{x}_B) \mapsto (\mathbf{x}_B,\mathbf{x}_A).
\end{equation}
A coupling is \textit{isotropic} if $\mathcal{P}F = F$,
otherwise \textit{anisotropic}.
Sources of anisotropy include surface effects in hydrodynamic oscillators \cite{von2024hydrodynamic}, contact interactions in nematodes \cite{quillen2021metachronal}, and the Dzyaloshinskii-Moriya interaction in two-dimensional spin systems \cite{silva2022incommensurate}.
The coupling parts $F^\pm$ can be decomposed into products of  
spatial coupling kernels that depend only 
on the displacement vector $\mathbf{x}_{BA} = \mathbf{x}_B - \mathbf{x}_A$, and 
harmonic modes that depend only 
on the relative phase $\varphi_{BA} = \varphi_B - \varphi_A$.
The complementary projection operators $\mathcal{P}^\pm = ( 1 \pm \mathcal{P})/2$
constrain this decomposition, allowing only certain combinations of these terms;
see End Matter {\color{blue}A}.

\paragraph{Model.}
    \begin{figure}[]
        \centering
        \includegraphics{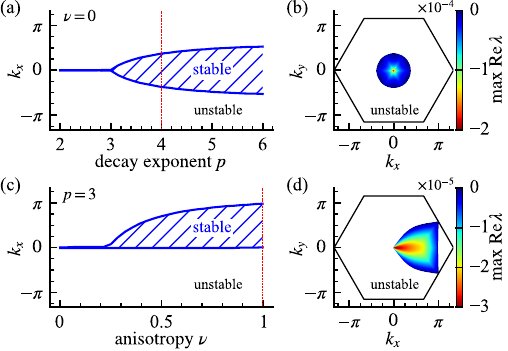}
        \caption{Stability of plane waves on a triangular lattice. (a) Stable wave numbers $k_x$ for isotropic coupling $\nu = 0$ as a function of $p$. (b) Linear growth rate $\mathrm{max} \,\mathrm{Re}\lambda=\mathrm{max}\,\lambda_-<0$ in the Brillouin zone with $\nu=0$ and $p=4$. (c) Stable wave numbers $k_x$ as a function of $\nu$ with $p=3$. (d) The same as in (b), except with $p=3$ and $\nu=1$. Red lines in (a,c) mark parameters in (b,d). \label{fig: 1}}
    \end{figure}
    \begin{figure*}[]
        \centering
        \includegraphics[]{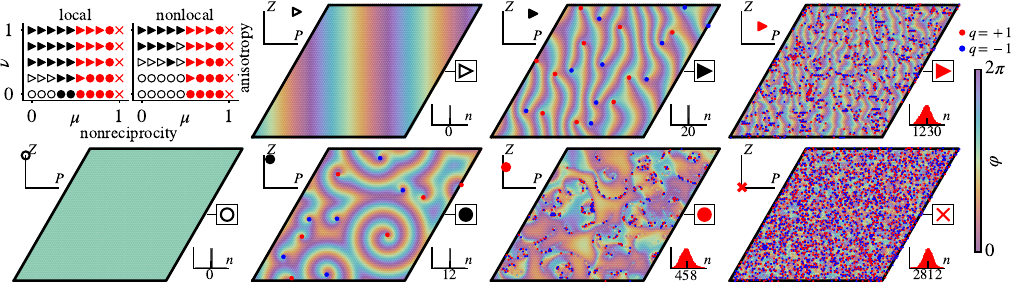}
        \caption{Phase diagram of patterns for different nonreciprocity $\mu$ and anisotropy $\nu$ of the coupling. The patterns are similar for both a coupling with the six neighbors of the triangular lattice (local) and power-law kernels with $p=3$ (nonlocal). For each symbol in the diagram a snapshot is shown that represents the typical pattern. Here, the top inset shows order parameter $Z$ and polarization $P$ of the pattern; the bottom inset depicts the pattern's distribution of defect number $n(t)$, where red color highlights disperse distributions. Defects are shown in red ($+1$) and blue ($-1$). Data are from simulations of \Eqs \eqref{eq: phase_dynamics} and \eqref{eq: example_both} with parameters listed in \cite{supplemental}. Supplemental videos illustrate the patterns \cite{supplementalVideo1,supplementalVideo2}. \label{fig: 2}}
    \end{figure*}
The structural constraints can be illustrated by a minimal model, where $F = F^- + F^+$ is given by
\begin{subequations} \label{eq: example_both}
    \begin{align} 
        F^- &= (1-\mu)\left[ g^+(\mathbf{x}_{BA}) \sin \varphi_{BA} + g^-(\mathbf{x}_{BA}) \cos \varphi_{BA} \right] , \label{eq: example} \\
        F^+ &= \mu \left[ g^+(\mathbf{x}_{BA}) \cos \varphi_{BA} - g^-(\mathbf{x}_{BA}) \sin \varphi_{BA} \right] .
    \end{align}
\end{subequations}
Here, the symmetry of the kernels $\mathcal{P} g^\pm = \pm g^\pm$ determines the allowed harmonics in $F^\pm$ [recall \Eq \eqref{eq: exchange}], while the parameter $\mu \in [0,1]$ is used to interpolate between reciprocal $\mu=0$ and antireciprocal $\mu=1$ couplings.

The choice of nonlocal coupling kernels is inspired by hydrodynamic interactions \cite{von2024hydrodynamic}, where isotropic couplings decay as $g^+ \propto (1-\nu) |\mathbf{x}_{BA}|^{-p}$ with an exponent $p$, and a preferred direction $\mathbf{e}_x = (1,0)$ causes a coupling anisotropy $g^- \propto  \nu (\mathbf{e}_{BA} \cdot \mathbf{e}_x) |\mathbf{x}_{BA}|^{-(p+1)}$ with $\mathbf{e}_{BA} = \mathbf{x}_{BA}/|\mathbf{x}_{BA}|$. The parameter $\nu \in [0,1]$ controls whether the coupling is isotropic  $\nu=0$ or anisotropic $\nu>0$. We also consider local couplings in which the power-laws are replaced by a coupling with the six nearest neighbors on the lattice $\Lambda$. Kernels are normalized; for details, see SM \cite{supplemental}.

Figure \ref{fig: 1} shows how stability according to \Eqs \eqref{eq: linear_growth_rate} and \eqref{eq: example} relates to the spatial coupling architecture. Isotropic couplings create stability that is symmetric under the inversion of wave direction $\mathbf{k} \mapsto -\mathbf{k}$ [\Fig \ref{fig: 1}{\color{blue}(b)}]. In this case, an instability of finite wavelength modes occurs at a critical exponent $p_\mathrm{crit} = 3$ [\Fig \ref{fig: 1}{\color{blue}(b)}], consistent with previous work \cite{omel2025partially}. However, this instability is remedied by sufficiently strong anisotropic couplings, as shown in \Fig \ref{fig: 1}{\color{blue}(c)}. Furthermore, in the anisotropic case, stability is asymmetric under the inversion of wave direction $\mathbf{k} \mapsto -\mathbf{k}$ [\Fig \ref{fig: 1}{\color{blue}(d)}]. This property is not specific to our choice of $F$ but follows from \Eq \eqref{eq: linear_growth_rate} by $\mathcal{P}^-$ symmetry.

\paragraph{Simulations.}  
We perform simulations of \Eq \eqref{eq: phase_dynamics} with $\eta_A = \omega_A = 0$ and \Eq \eqref{eq: example_both}, using a pseudo-spectral method for a periodic lattice $\Lambda$ with $N=75 \times 75$ \cite{supplemental}. Parameter studies are carried out by averaging over ensembles of simulations using 100 different initial conditions. 

Emergent patterns are characterized using the complex vector $\mathbf{Z} = (Z_1,Z_2) = \langle \mathbf{Z}_A \rangle_A$ with $\mathbf{Z}_A = ( e^{i\Delta_{\mathbf{a}_1,A}},e^{i\Delta_{\mathbf{a}_2,A}} )$ and $\mathbf{\Delta}_A = (\Delta_{\mathbf{a}_1,A},\Delta_{\mathbf{a}_2,A})$, where $\Delta_{\mathbf{a}_i,A}$ is the phase difference along the $i$th lattice coordinate at site $\mathbf{x}_A$ and $\langle \cdot \rangle_A$ denotes averaging over the lattice. The quantities $Z_1$ and $Z_2$ resemble the Kuramoto order parameter, but measure phase-locking in each direction of the lattice independently. Thus, the phase gradient coherence 
\begin{equation}
   Z = \frac{1}{\sqrt{2}} \sqrt{|Z_1|^2+|Z_2|^2}
\end{equation}
with $Z \in [0,1]$, distinguishes ordered patterns $Z > 0$ from uniform disorder $Z \to 0$. Patterns with a preferred direction are distinguished from isotropic cases by the pattern polarization $P=|\langle \mathbf{P}_A \rangle_A|$ with $\mathbf{P}_A = \mathbf{\Delta}_A / |\mathbf{\Delta}_A|$ and $P \in [0,1]$. It indicates isotropic $P \to 0$ and polarized patterns $P > 0$; for details, see SM \cite{supplemental}. 

Furthermore, we define the local winding number
\begin{equation}
    q_\triangle = \frac{1}{2\pi} \sum_{B,A\circlearrowleft\triangle} \varphi_{BA} ,
\end{equation}
where the sum is calculated counter-clockwise along the vertices
of a plaquette $\triangle$ of the triangular lattice $\Lambda$ \cite{supplemental}. Defects are defined by $q_\triangle = \pm 1$ and reside on the sites of the hexagonal dual lattice. The statistics of the defect number $n(t) = \sum_\triangle |q_\triangle|$ characterizes a transition between ordered and disordered collective dynamics, as we will demonstrate below.
    
Figure \ref{fig: 2} shows the typical patterns emerging from random initial phases; Supplemental Videos (SV) \cite{supplementalVideo1,supplementalVideo2} illustrate the pattern zoo. These patterns are either polarized (top row in \Fig \ref{fig: 2}) or isotropic (bottom row). Despite the unconditional stability of wave patterns for local couplings [\Fig \ref{fig: 1}{\color{blue}(a)}], patterns with a preferred direction typically emerge only for anisotropic couplings $\nu \neq 0$.

Characteristic behaviors of defects distinguish the patterns in \Fig \ref{fig: 2} qualitatively. Uniform phase order ($\circ$) and wave patterns ($\triangleright$), with no defects, as well as spiral waves ($\bullet$) and wave patterns with a few defects ($\blacktriangleright$), are characterized by a static defect number,  as shown by insets in \Fig \ref{fig: 2}. In instances of strong anisotropy, defects can propagate along a preferred direction, corresponding to a quasi-static defect number \cite{supplementalVideo1}. On the other hand, uniform disorder ({\color{red}$\times$}) and dynamic patterns of coexisting  order and disorder, either isotropic ({\color{red}$\bullet$}) or polarized ({\color{red}$\blacktriangleright$}), exhibit strong fluctuations in the defect number, resulting in disperse defect number distributions.
    
\paragraph{Annihilation and creation of defects.}
    
\begin{figure}[]
        \centering
        \includegraphics[scale=1]{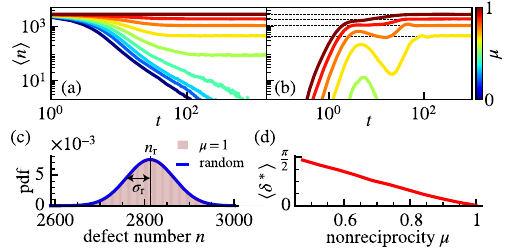}
        \caption{Defect number $n(t)$ for initial phases drawn randomly from $(-\delta,\delta]$ with $\delta=\pi$ in (a) and $\delta=0.45\pi$ in (b). An ensemble of random phases in (a) has a distribution of defect number with mean $n_\mathrm{r}$ and standard deviation $\sigma_\mathrm{r}$. Initial conditions in (b) are defect-free. (c) Distribution of defect number $n(t)$ for antireciprocal coupling $\mu = 1$ (brown), compared to random control given by the initial defect number distribution of (a) [blue]. (d) Threshold $\delta^\ast$ for defect creation in defect-free initial conditions similar to (b),  but with $\delta \in [0,\pi/2)$. Data are ensemble averaged \cite{supplemental}. Parameters: $\nu=0$, $p=3$. \label{fig: 3}}
    \end{figure}

Opposite defect behaviors result from reciprocal and antireciprocal couplings. The SVs \cite{supplementalVideo3,supplementalVideo4} show relaxational dynamics caused by reciprocal coupling. Here, defects initially present in a random state are annihilated in pair collisions, converging towards uniform order [$\mu=0$ in \Fig \ref{fig: 3}{\color{blue}(a)}]. In contrast, the SVs \cite{supplementalVideo5,supplementalVideo6} illustrate divergence-free dynamics created by antireciprocal coupling. In this case, self proliferating defects are nucleated in an initially ordered state with a finite perturbation [$\mu=1$ in \Fig \ref{fig: 3}{\color{blue}(b)}]. After a transient, the defect statistics become indistinguishable from random phase statistics with a mean number of defects $n_\mathrm{r} = N/2$  \cite{vachaspati1991formation,bowick1994cosmological}; see \Fig \ref{fig: 3}{\color{blue}(c)}. Numerically, we find a standard deviation  $\sigma_\mathrm{r} \approx \sqrt{N/2}$. For $\mu \neq 1$, uniform phase order is always linearly stable (\Fig \ref{fig: 1}). Thus, a finite perturbation threshold is necessary for defect creation, as shown in \Fig \ref{fig: 3}{\color{blue}(d)}.
    
A nonreciprocal coupling mixes these two defect behaviors, causing the arrest of the annihilation process in simulations with initial disorder and $\mu > 0.5$ [\Fig\ref{fig: 3}{\color{blue}(a)}]. Instead, an annihilation--creation balance is created that supports a large number of defects ($>100$) dependent on $\mu$. Similarly, the creation of defects in perturbed uniform order requires $\mu > 0.5$ and results in the same annihilation--creation balance, as depicted in \Fig\ref{fig: 3}{\color{blue}(b)}. Defect number time series $n(t)$ for $\nu >0$ are consistent with \Fig\ref{fig: 3}\blue{(a)}; see SM \cite{supplemental}.

\begin{figure}[]
        \centering
        \includegraphics[scale=1]{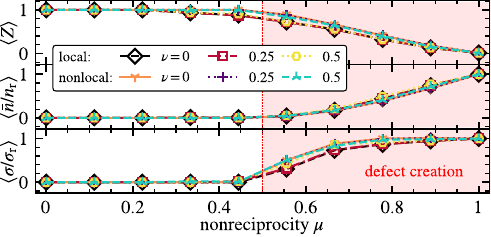}
        \caption{Order parameter $Z$, mean $\bar{n}$, and standard deviation $\sigma$ of defect number as functions of $\mu$, for various $\nu$ at local and nonlocal coupling. Statistics are compared to the random phase statistics with $n_\mathrm{r}$ and $\sigma_\mathrm{r}$ of \Fig\ref{fig: 3}\blue{(c)}. Data are ensemble averaged \cite{supplemental}. \label{fig: 4}}
    \end{figure}

\paragraph{Collective dynamics transition.}
Defect creation disrupts phase ordering in a stereotypical manner across different coupling configurations. Figure \ref{fig: 4} shows the relationship between the order parameter $Z$ and defect statistics as $\mu$ increases, for six combinations of coupling kernels and anisotropy. All cases exhibit the same transition: substantial fluctuations in the defect number with a standard deviation $\sigma > 0$ emerge near a critical value $\mu_\mathrm{crit} \approx 1/2$ (red line), signaling the onset of defect creation. Beyond this point, the system undergoes a continuous transition from ordered patterns with $Z \approx 1$ to uniform disorder with $Z \approx 0$, accompanied by an increasing mean number of defects $\bar{n}$. As $\mu \to 1$, all parameter combinations result in random phase statistics. 

\paragraph{Discussion.}

Our work establishes coupling symmetry as organizing principle for pattern formation in nonequilibrium phase dynamics, providing a common basis to describe known phenomena, including synchronization \cite{kuramoto2002coexistence,uchida2010synchronization}, rotating spirals \cite{paullet1994stable,kim2004pattern,lauter2015pattern}, traveling waves \cite{Meng.Golestanian2021,quillen2021metachronal}, chimera states  \cite{omel2018mathematics,parastesh2021chimeras,liu2026topological}, and dynamically disordered collective patterns that can be isotropic \cite{uchida2010synchronization} or polarized \cite{kanale2022spontaneous}. Within this framework, reciprocal coupling generates ordered patterns,
where the anisotropy of the coupling controls the polarity of the pattern.
In contrast, antireciprocal coupling causes disorder with the same defect statistics as a random pattern.
In the nonreciprocal case, which mixes these fundamental couplings, order and disorder coexist for $\mu > 0.5$, whereby disordered patches appear and disappear throughout an ordered background, regardless of whether the coupling is local or nonlocal. These general observations should extend broadly to models of physical systems with analogous coupling symmetries. 

Linear stability of wave patterns does not necessarily imply the emergence of uniform waves from random initial conditions.
Increasingly strong antireciprocal coupling leads to wave patterns with an increasing number of 
embedded areas of disorder.
Indeed, similar patterns are observed in experiments with cilia carpets \cite{ringers2023novel} and detailed simulations thereof \cite{elgeti2013emergence}.
For hydrodynamic synchronization, we find that no stable wave patterns exist for isotropic coupling and the hydrodynamic power-law decay $r^{-3}$ near a wall
\footnote{This statement refers to attractive coupling in \Eq \eqref{eq: phase_dynamics}, where stable wave patterns have long wavelengths. For repulsive coupling, short wavelength patterns are stable instead. In this case, no instability occurs at $p=3$.}; hence, traveling waves in cilia carpets require a sufficiently strong coupling anisotropy. 

An interesting comparison is between the $XY$ model and the nonreciprocal model of \Eq \eqref{eq: example_both}, which contains the $XY$ model at zero temperature as a special case for reciprocal coupling ($\mu=0$). Conversely, antireciprocal coupling ($\mu=1$) predicts random phase statistics, superficially similar to the $XY$ model at infinite temperature. However, the order-disorder transition in our model is different compared to the $XY$ scenario, where the transition is related to the unbinding of defect pairs \cite{drouin2022kosterlitz}. Here, the transition is related to the active creation of defects by strong enough antireciprocal coupling and the associated occurrence of disordered patches.

Earlier nonreciprocal extensions of the $XY$ model consider vision cone interactions, which cause long-range order at finite temperatures \cite{loos2023long,rouzaire2025nonreciprocal}. Vision cones break continuous phase-shift invariance, violating a prerequisite of the Mermin-Wagner theorem \cite{mermin1966absence}. 
Furthermore, Kuramoto models with multiple species exhibit nonreciprocity due to asymmetric couplings between species \cite{hong2011kuramoto,fruchart2021non}. 
Our model retains phase-shift symmetry and realizes nonreciprocity using a single species.

The symmetry-based decomposition of phase coupling presented here should readily generalize to more complex applications with irregular coupling topology, e.g.,
random networks \cite{ResOH2006,RodPJK2016}, systems with delays \cite{SetSA2008,LeeROA2011}, neural systems \cite{UhlS2006,LehBHKRSW2009}, various motile oscillators \cite{o2017oscillators,grossmann2016superdiffusion,levis2017synchronization}, and bird flocks \cite{vicsek1995novel}. Arrays of coupled lasers with tunable couplings \cite{pando2024synchronization} could allow experimental tests of our theory.

\paragraph{Acknowledgments.}
BMF was supported by the Deutsche Forschungsgemeinschaft (DFG, German Research Foundation) under Germany's Excellence Strategy EXC-2068-390729961. The work of OEO was supported by the DFG under Grant No.~OM99/3-1.

\bibliography{biblio}

@article{mermin1966absence,
  title={Absence of ferromagnetism or antiferromagnetism in one-or two-dimensional isotropic Heisenberg models},
  author={Mermin, N David and Wagner, Herbert},
  journal={Phys. Rev. Lett.},
  volume={17},
  number={22},
  pages={1133},
  year={1966},
  publisher={APS}
}

@article{brumley2012hydrodynamic,
  title={Hydrodynamic synchronization and metachronal waves on the surface of the colonial alga Volvox carteri},
  author={Brumley, Douglas R and Polin, Marco and Pedley, Timothy J and Goldstein, Raymond E},
  journal={Phys. Rev. Lett.},
  volume={109},
  number={26},
  pages={268102},
  year={2012},
  publisher={APS}
}

@article{o2017oscillators,
  title={Oscillators that sync and swarm},
  author={O’Keeffe, Kevin P and Hong, Hyunsuk and Strogatz, Steven H},
  journal={Nat. Commun.},
  volume={8},
  number={1},
  pages={1504},
  year={2017},
  publisher={Nature Publishing Group UK London}
}

@article{friedrich2012flagellar,
  title={Flagellar synchronization independent of hydrodynamic interactions},
  author={Friedrich, Benjamin M and J{\"u}licher, Frank},
  journal={Phys. Rev. Lett.},
  volume={109},
  number={13},
  pages={138102},
  year={2012},
  publisher={APS}
}

@article{hong2011kuramoto,
  title={Kuramoto model of coupled oscillators with positive and negative coupling parameters: an example of conformist and contrarian oscillators},
  author={Hong, Hyunsuk and Strogatz, Steven H},
  journal={Phys. Rev. Lett.},
  volume={106},
  number={5},
  pages={054102},
  year={2011},
  publisher={APS}
}

@article{gupta2014kuramoto,
  title={Kuramoto model of synchronization: equilibrium and nonequilibrium aspects},
  author={Gupta, Shamik and Campa, Alessandro and Ruffo, Stefano},
  journal={J. Stat. Mech.},
  volume={2014},
  number={8},
  pages={R08001},
  year={2014},
  publisher={IOP Publishing and SISSA}
}

@article{loos2020irreversibility,
  title={Irreversibility, heat and information flows induced by non-reciprocal interactions},
  author={Loos, Sarah AM and Klapp, Sabine HL},
  journal={New J. Phys.},
  volume={22},
  number={12},
  pages={123051},
  year={2020},
  publisher={IOP Publishing}
}

@article{kosterlitz1974critical,
  title={The critical properties of the two-dimensional xy model},
  author={Kosterlitz, J Michael},
  journal={J. Phys. C: Solid State Phys.},
  volume={7},
  number={6},
  pages={1046--1060},
  year={1974}
}

@Article{Lenz2006,
  author   = {Lenz, P. and Ryskin, A.},
  journal  = {Phys. Biol.},
  title    = {{Collective effects in ciliar arrays}},
  year     = {2006},
  number   = {4},
  pages    = {285--294},
  volume   = {3},
  doi      = {10.1088/1478-3975/3/4/006},
  fjournal = {Physical Biology},
}

@article{silva2022incommensurate,
  title={Incommensurate phases in the two-dimensional XY model with Dzyaloshinskii-Moriya interactions},
  author={Silva, G Albuquerque and Plascak, JA and Landau, DP},
  journal={Phys. Rev. E},
  volume={106},
  number={4},
  pages={044116},
  year={2022},
  publisher={APS}
}

@Article{Theers.Winkler2013,
  author    = {Theers, Mario and Winkler, Roland G.},
  journal   = {Phys. Rev. E},
  title     = {Synchronization of rigid microrotors by time-dependent hydrodynamic interactions},
  year      = {2013},
  number    = {2},
  pages     = {023012},
  volume    = {88},
  doi       = {10.1103/PhysRevE.88.023012},
  publisher = {APS},
}

@Article{masoud2019reciprocal,
  author    = {Masoud, H. and Stone, H. A.},
  journal   = {J. Fluid Mech.},
  title     = {The reciprocal theorem in fluid dynamics and transport phenomena},
  year      = {2019},
  pages     = {P1},
  volume    = {879},
  doi       = {10.1017/jfm.2019.553},
  fjournal  = {Journal of Fluid Mechanics},
  publisher = {Cambridge University Press},
}

@Article{quillen2021metachronal,
  author    = {Quillen, A. C. and Peshkov, A. and Wright, E. and McGaffigan, S.},
  journal   = {Phys. Rev. E},
  title     = {Metachronal waves in concentrations of swimming Turbatrix aceti nematodes and an oscillator chain model for their coordinated motions},
  year      = {2021},
  number    = {1},
  pages     = {014412},
  volume    = {104},
  fjournal  = {Physical Review E},
  publisher = {APS},
}

@Article{quillen2023robust,
  author    = {Quillen, A. C.},
  journal   = {Phys. Rev. E},
  title     = {Robust formation of metachronal waves in directional chains of phase oscillators},
  year      = {2023},
  number    = {3},
  pages     = {034401},
  volume    = {107},
  doi       = {10.1103/physreve.107.034401},
  fjournal  = {Physical Review E},
  publisher = {APS},
}

@misc{supplemental,
  author       = {},
  title        = {Supplemental Material},
  howpublished = {Available as supplementary material accompanying this article},
  note         = {}
}

@misc{supplementalVideo1,
  author       = {},
  title        = {Supplemental Video 1: Overview of emergent patterns for local couplings},
  howpublished = {Available as supplementary material accompanying this article},
  note         = {}
}

@misc{supplementalVideo2,
  author       = {},
  title        = {Supplemental Video 2: Overview of emergent patterns for nonlocal couplings with $p=3$},
  howpublished = {Available as supplementary material accompanying this article},
  note         = {}
}

@misc{supplementalVideo3,
  author       = {},
  title        = {Supplemental Video 3: Defect annihilation for nonlocal couplings with $p=3$},
  howpublished = {Available as supplementary material accompanying this article},
  note         = {}
}

@misc{supplementalVideo4,
  author       = {},
  title        = {Supplemental Video 4: Defect annihilation for local couplings},
  howpublished = {Available as supplementary material accompanying this article},
  note         = {}
}

@misc{supplementalVideo5,
  author       = {},
  title        = {Supplemental Video 5: Defect creation for nonlocal couplings with $p=3$},
  howpublished = {Available as supplementary material accompanying this article},
  note         = {}
}

@misc{supplementalVideo6,
  author       = {},
  title        = {Supplemental Video 6: Defect annihilation for local couplings},
  howpublished = {Available as supplementary material accompanying this article},
  note         = {}
}

@article{tonjes2010synchronization,
  title={Synchronization transition of identical phase oscillators in a directed small-world network},
  author={T{\"o}njes, Ralf and Masuda, Naoki and Kori, Hiroshi},
  journal={Chaos},
  volume={20},
  number={3},
  year={2010},
  publisher={AIP Publishing}
}

@article{rouzaire2025nonreciprocal,
  title={Nonreciprocal interactions reshape topological defect annihilation},
  author={Rouzaire, Ylann and Pearce, Daniel JG and Pagonabarraga, Ignacio and Levis, Demian},
  journal={Phys. Rev. Lett.},
  volume={134},
  number={16},
  pages={167101},
  year={2025},
  publisher={APS}
}

@Article{fruchart2021non,
  author    = {Fruchart, Michel and Hanai, Ryo and Littlewood, Peter B and Vitelli, Vincenzo},
  journal   = {Nature},
  title     = {Non-reciprocal phase transitions},
  year      = {2021},
  number    = {7854},
  pages     = {363--369},
  volume    = {592},
  doi       = {10.1038/s41586-021-03375-9},
  publisher = {Nature Publishing Group UK London},
}

@Book{kuramoto1984chemical,
  author    = {Kuramoto, Y.},
  publisher = {Springer},
  title     = {Chemical turbulence},
  year      = {1984},
  doi       = {10.1007/978-3-642-69689-3_7},
}

@Book{pikovsky2001synchronization,
  author    = {Pikovsky, A. and Rosenblum, M. and Kurths, J.},
  publisher = {Cambridge university press},
  title     = {Synchronization},
  year      = {2001},
  volume    = {12},
  doi       = {10.1017/cbo9780511755743}
}

@article{kosterlitz1973ordering,
  title={Ordering, metastability and phase transitions in two-dimensional systems},
  author={Kosterlitz, John Michael and Thouless, David James},
  journal={J. Phys. C: Solid State Phys.},
  volume={6},
  number={7},
  pages={1181--1203},
  year={1973}
}

@article{kuramoto2026half,
  title={Half a century of the theory of synchronization},
  author={Kuramoto, Yoshiki},
  journal={J. Stat. Mech.},
  volume={2026},
  number={4},
  pages={044001},
  year={2026},
  publisher={IOP Publishing}
}

@article{kuramoto1975self,
  title={Self-entrainment of a population of coupled non-linear oscillators},
  author={Kuramoto, Yoshiki},
  journal={Mathematical Problems in Theoretical Physics},
  volume={39},
  pages={420--422},
  year={1975}
}

@article{kuramoto2002coexistence,
  title={Coexistence of Coherence and Incoherence in Nonlocally Coupled Phase Oscillators.},
  author={Kuramoto, Y and Battogtokh, D},
  journal={Nonlinear Phenom. Complex Syst.},
  volume={5},
  number={4},
  pages={380--385},
  year={2002}
}

@article{sakaguchi1988mutual,
  title={Mutual entrainment in oscillator lattices with nonvariational type interaction},
  author={Sakaguchi, Hidetsugu and Shinomoto, Shigeru and Kuramoto, Yoshiki},
  journal={Prog. Theor. Phys.},
  volume={79},
  number={5},
  pages={1069--1079},
  year={1988},
  publisher={Oxford University Press}
}

@article{omel2018mathematics,
  title={The mathematics behind chimera states},
  author={Omel’chenko, Oleh E},
  journal={Nonlinearity},
  volume={31},
  number={5},
  pages={R121--R164},
  year={2018},
  publisher={IOP Publishing}
}

@article{omel2025partially,
  title={Partially Coherent Twisted States in Two-Dimensional Arrays of Phase Oscillators: Interplay of Nonlocal Coupling and Heterogeneity},
  author={Omel’chenko, Oleh E},
  journal={J. Nonlinear Sci.},
  volume={35},
  number={3},
  pages={58},
  year={2025},
  publisher={Springer}
}

@article{acebron2005kuramoto,
  title={The Kuramoto model: A simple paradigm for synchronization phenomena},
  author={Acebr{\'o}n, Juan A and Bonilla, Luis L and P{\'e}rez Vicente, Conrad J and Ritort, F{\'e}lix and Spigler, Renato},
  journal={Rev. Mod. Phys.},
  volume={77},
  number={1},
  pages={137--185},
  year={2005},
  publisher={APS}
}

@article{parastesh2021chimeras,
  title={Chimeras},
  author={Parastesh, Fatemeh and Jafari, Sajad and Azarnoush, Hamed and Shahriari, Zahra and Wang, Zhen and Boccaletti, Stefano and Perc, Matja{\v{z}}},
  journal={Phys. Rep.},
  volume={898},
  pages={1--114},
  year={2021},
  publisher={Elsevier}
}

@article{breakspear2010generative,
  title={Generative models of cortical oscillations: neurobiological implications of the Kuramoto model},
  author={Breakspear, Michael and Heitmann, Stewart and Daffertshofer, Andreas},
  journal={Front. Hum. Neurosci.},
  volume={4},
  pages={190},
  year={2010},
  publisher={Frontiers Research Foundation}
}

@article{kosterlitz2016kosterlitz,
  title={Kosterlitz--Thouless physics: a review of key issues},
  author={Kosterlitz, J Michael},
  journal={Rep. Prog. Phys.},
  volume={79},
  number={2},
  pages={026001},
  year={2016},
  publisher={IOP Publishing}
}

@article{wiley2006size,
  title={The size of the sync basin},
  author={Wiley, Daniel A and Strogatz, Steven H and Girvan, Michelle},
  journal={Chaos},
  volume={16},
  number={1},
  year={2006},
  publisher={AIP Publishing}
}

@article{kim2004pattern,
  title={Pattern formation in a two-dimensional array of oscillators with phase-shifted coupling},
  author={Kim, Pan-Jun and Ko, Tae-Wook and Jeong, Hawoong and Moon, Hie-Tae},
  journal={Phys. Rev. E},
  volume={70},
  number={6},
  pages={065201},
  year={2004},
  publisher={APS}
}

@article{loos2023long,
  title={Long-range order and directional defect propagation in the nonreciprocal XY model with vision cone interactions},
  author={Loos, Sarah AM and Klapp, Sabine HL and Martynec, Thomas},
  journal={Phys. Rev. Lett.},
  volume={130},
  number={19},
  pages={198301},
  year={2023},
  publisher={APS}
}

@article{lauter2015pattern,
  title={Pattern phase diagram for two-dimensional arrays of coupled limit-cycle oscillators},
  author={Lauter, Roland and Brendel, Christian and Habraken, Steven JM and Marquardt, Florian},
  journal={Phys. Rev. E},
  volume={92},
  number={1},
  pages={012902},
  year={2015},
  publisher={APS}
}

@article{paullet1994stable,
  title={Stable rotating waves in two-dimensional discrete active media},
  author={Paullet, Joseph E and Ermentrout, G Bard},
  journal={SIAM J. Appl. Math.},
  volume={54},
  number={6},
  pages={1720--1744},
  year={1994},
  publisher={SIAM}
}

@article{ermentrout2026nonlocal,
  title={Nonlocal Continuum Models for Oscillatory Media: Dynamics of Phase Equations},
  author={Ermentrout, Bard and Watt, Cameron and Zhang, Gavin},
  journal={Collections},
  volume={59},
  number={02},
  year={2026}
}

@article{ermentrout2001traveling,
  title={Traveling electrical waves in cortex: insights from phase dynamics and speculation on a computational role},
  author={Ermentrout, G Bard and Kleinfeld, David},
  journal={Neuron},
  volume={29},
  number={1},
  pages={33--44},
  year={2001},
  publisher={Elsevier}
}

@article{uchida2010synchronization,
  title={Synchronization and collective dynamics in a carpet of microfluidic rotors},
  author={Uchida, Nariya and Golestanian, Ramin},
  journal={Phys. Rev. Lett.},
  volume={104},
  number={17},
  pages={178103},
  year={2010},
  publisher={APS}
}

@article{von2025synchronization,
  title={Synchronization and metachronal waves of elastic cilia caused by unsteady viscous flow},
  author={von Kenne, Albert and Schmelter, Sonja and Stark, Holger and B{\"a}r, Markus},
  journal={Phys. Rev. Research},
  volume={7},
  number={1},
  pages={L012029},
  year={2025},
  publisher={APS}
}

@article{von2024hydrodynamic,
  title={Hydrodynamic synchronization of elastic cilia: How surface effects determine the characteristics of metachronal waves},
  author={von Kenne, Albert and B{\"a}r, Markus and Niedermayer, Thomas},
  journal={Phys. Rev. E},
  volume={109},
  number={5},
  pages={054407},
  year={2024},
  publisher={APS}
}

@article{ringers2023novel,
  title={Novel analytical tools reveal that local synchronization of cilia coincides with tissue-scale metachronal waves in zebrafish multiciliated epithelia},
  author={Ringers, Christa and Bialonski, Stephan and Ege, Mert and Solovev, Anton and Hansen, Jan Niklas and Jeong, Inyoung and Friedrich, Benjamin M and Jurisch-Yaksi, Nathalie},
  journal={eLife},
  volume={12},
  pages={e77701},
  year={2023},
  publisher={eLife Sciences Publications, Ltd}
}

@article{uchida2011generic,
  title={Generic conditions for hydrodynamic synchronization},
  author={Uchida, Nariya and Golestanian, Ramin},
  journal={Phys. Rev. Lett.},
  volume={106},
  number={5},
  pages={058104},
  year={2011},
  publisher={APS}
}

@article{niedermayer2008synchronization,
  title={Synchronization, phase locking, and metachronal wave formation in ciliary chains},
  author={Niedermayer, Thomas and Eckhardt, Bruno and Lenz, Peter},
  journal={Chaos},
  volume={18},
  number={3},
  year={2008},
  publisher={AIP Publishing}
}

@article{elgeti2013emergence,
  title={Emergence of metachronal waves in cilia arrays},
  author={Elgeti, Jens and Gompper, Gerhard},
  journal={Proc. Natl. Acad. Sci. U.S.A.},
  volume={110},
  number={12},
  pages={4470--4475},
  year={2013},
  publisher={National Academy of Sciences}
}

@article{Meng.Golestanian2021,
  author = {Meng, Fanlong and Bennett, Rachel R. and Uchida, Nariya and Golestanian, Ramin},
  title = {Conditions for metachronal coordination in arrays of model cilia},
  journal = {Proc. Natl. Acad. Sci. U.S.A.},
  year = 2021,
  volume = {118},
  pages = {e2102828118},
  doi = {10.1073/pnas.2102828118},
}

@Article{Vilfan.Julicher2006,
  author    = {Vilfan, Andrej and J\"ulicher, Frank},
  journal   = {Phys. Rev. Lett.},
  title     = {Hydrodynamic Flow Patterns and Synchronization of Beating Cilia},
  year      = {2006},
  number    = {5},
  pages     = {058102},
  volume    = {96},
  doi       = {10.1103/PhysRevLett.96.058102},
  publisher = {APS},
}

@article{kanale2022spontaneous,
  title={Spontaneous phase coordination and fluid pumping in model ciliary carpets},
  author={Kanale, Anup V and Ling, Feng and Guo, Hanliang and F{\"u}rthauer, Sebastian and Kanso, Eva},
  journal={Proc. Natl. Acad. Sci. U.S.A.},
  volume={119},
  number={45},
  pages={e2214413119},
  year={2022},
  publisher={National Academy of Sciences}
}

@article{gilpin2020multiscale,
  title={The multiscale physics of cilia and flagella},
  author={Gilpin, William and Bull, Matthew Storm and Prakash, Manu},
  journal={Nat. Rev. Phys.},
  volume={2},
  number={2},
  pages={74--88},
  year={2020},
  publisher={Nature Publishing Group UK London}
}

@article{totz2018spiral,
  title={Spiral wave chimera states in large populations of coupled chemical oscillators},
  author={Totz, Jan Frederik and Rode, Julian and Tinsley, Mark R and Showalter, Kenneth and Engel, Harald},
  journal={Nat. Phys.},
  volume={14},
  number={3},
  pages={282--285},
  year={2018},
  publisher={Nature Publishing Group UK London}
}

@article{grossmann2016superdiffusion,
  title={Superdiffusion, large-scale synchronization, and topological defects},
  author={Gro{\ss}mann, Robert and Peruani, Fernando and B{\"a}r, Markus},
  journal={Phys. Rev. E},
  volume={93},
  number={4},
  pages={040102},
  year={2016},
  publisher={APS}
}

@article{liu2026topological,
  title={Topological defects in spiral wave chimera states},
  author={Liu, Lintao and Uchida, Nariya},
  journal={Phys. Rev. E},
  volume={113},
  number={5},
  pages={054207},
  year={2026},
  publisher={APS}
}

@article{pando2024synchronization,
  title={Synchronization in coupled laser arrays with correlated and uncorrelated disorder},
  author={Pando, Amit and Gadasi, Sagie and Bernstein, Eran and Stroev, Nikita and Friesem, Asher and Davidson, Nir},
  journal={Phys. Rev. Lett.},
  volume={133},
  number={11},
  pages={113803},
  year={2024},
  publisher={APS}
}

@article{bowick1994cosmological,
  title={The cosmological Kibble mechanism in the laboratory: string formation in liquid crystals},
  author={Bowick, Mark J and Chandar, L and Schiff, Eric A and Srivastava, Ajit M},
  journal={Science},
  volume={263},
  number={5149},
  pages={943--945},
  year={1994},
  publisher={American Association for the Advancement of Science}
}

@article{vachaspati1991formation,
  title={Formation of topological defects},
  author={Vachaspati, Tanmay},
  journal={Phys. Rev. D},
  volume={44},
  number={12},
  pages={3723},
  year={1991},
  publisher={APS}
}

@article{heinrich2011collective,
  title={Collective dynamics in optomechanical arrays},
  author={Heinrich, Georg and Ludwig, Max and Qian, Jiang and Kubala, Bj{\"o}rn and Marquardt, Florian},
  journal={Phys. Rev. Lett.},
  volume={107},
  number={4},
  pages={043603},
  year={2011},
  publisher={APS}
}

@article{drouin2022kosterlitz,
  title={The Kosterlitz-Thouless phase transition: an introduction for the intrepid student},
  author={Drouin-Touchette, Victor},
  journal={arXiv preprint arXiv:2207.13748},
  year={2022}
}

@article{vicsek1995novel,
  title={Novel type of phase transition in a system of self-driven particles},
  author={Vicsek, Tam{\'a}s and Czir{\'o}k, Andr{\'a}s and Ben-Jacob, Eshel and Cohen, Inon and Shochet, Ofer},
  journal={Phys. Rev. Lett.},
  volume={75},
  number={6},
  pages={1226},
  year={1995},
  publisher={APS}
}

@article{DeMODS2008,
 title = {Dynamical quorum sensing: Population density encoded in cellular dynamics},
 author = {De Monte, S. and d'Ovidio, F. and Dan{\o}, S. and S{\o}rensen, P. G.},
 year = {2008},
 journal = {Proc. Natl. Acad. Sci. U.S.A.},
 volume = {104},
 pages = {18377--18381}
}

@article{TayTWHS2009,
 title = {Dynamical quorum sensing and synchronization in large populations of chemical oscillators},
 author = {Taylor, A. F. and Tinsley, M. R. and Wang, F. and Huang, Z. and Showalter, K.},
 year = {2009},
 journal = {Science},
 volume = {323},
 pages = {614--616}
}

@article{YamIMOYKO2003,
 title = {Synchronization of cellular clocks in the suprachiasmatic nucleus},
 author = {Yamaguchi, S. and Isejima, H. and Matsuo, T. and Okura, R. and Yagita, K. and Kobayashi, M. and Okamura, H.},
 year = {2003},
 journal = {Science},
 volume = {302},
 pages = {1408--1412}
}

@article{GutNKEMFHJKKHG2025,
 title = {Circadian coupling orchestrates cell growth},
 author = {Gutu, N. and Nordentoft, M. S. and Kuhn, M. and Ector, C. and M{\"o}ser, M. and Finger, A.-M. and Heltberg, M. S. and Jensen, M. H. and Keilholz, U. and Kramer, A. and Herzel, H. and Granada, A. E.},
 year = {2025},
 journal = {Nat. Phys.},
 volume = {21},
 pages = {768--777}
}

@article{UhlS2006,
 title = {Neural synchrony in brain disorders: relevance for cognitive dysfunctions and pathophysiology},
 author = {Uhlhaas, P. J. and Singer, W.},
 year = {2006},
 journal = {Neuron},
 volume = {52},
 pages = {155--168}
}

@article{LehBHKRSW2009,
 title = {Synchronization phenomena in human epileptic brain networks},
 author = {Lehnertz, K. and Bialonski, S. and Horstmann, M. T. and Krug, D. and Rothkegel, A. and Staniek, M. and Wagner, T.},
 year = {2009},
 journal = {J. Neurosci. Methods},
 volume = {183},
 pages = {42--48}
}

@Book{Katznelson,
  author    = {Katznelson, Y.},
  publisher = {Cambridge University Press},
  title     = {An Introduction to Harmonic Analysis},
  year      = {2004},
  doi       = {10.1017/CBO9781139165372},
}

@article{KurN2019,
	Author = {Y. Kuramoto and H. Nakao},
	Journal = {Philos. Trans. R. Soc. A},
	Pages = {20190041},
	Title = {On the concept of dynamical reduction: the case of coupled oscillators},
	Volume = {377},
	Year = {2019}
}

@article{PieD2019,
	Author = {B. Pietras and A. Daffertshofer},
	Journal = {Phys. Rep.},
	Pages = {1--105},
	Title = {Network dynamics of coupled oscillators and phase reduction techniques},
	Volume = {819},
	Year = {2019}
}

@article{levis2017synchronization,
  title={Synchronization in dynamical networks of locally coupled self-propelled oscillators},
  author={Levis, Demian and Pagonabarraga, Ignacio and D{\'\i}az-Guilera, Albert},
  journal={Phys. Rev. X},
  volume={7},
  number={1},
  pages={011028},
  year={2017},
  publisher={APS}
}

@article{HauTK2021,
  author={Haugland, Sindre W. and Tosolini, Anton and Krischer, Katharina},
  title={Between synchrony and turbulence: intricate hierarchies of coexistence patterns},
  journal={Nat. Commun.},
  volume={12},
  pages={5634},
  year={2021},
  publisher={Springer Nature},
  doi = {10.1038/s41467-021-25907-7},
  url = {https://doi.org/10.1038/s41467-021-25907-7}
}

@article{PatK2021,
  author={Patzauer, Maximilian and Krischer, Katharina},
  title={Self-organized multifrequency clusters in an oscillating electrochemical system with strong nonlinear coupling},
  journal={Phys. Rev. Lett.},
  volume={126},
  pages={194101},
  year={2021},
  publisher={APS},
  doi = {10.1103/PhysRevLett.126.194101},
  url = {https://doi.org/10.1103/PhysRevLett.126.194101}
}

@article{ResOH2006,
    author = {Restrepo, Juan G. and Ott, Edward and Hunt, Brian R.},
    title = {Synchronization in large directed networks of coupled phase oscillators},
    journal = {Chaos: An Interdisciplinary Journal of Nonlinear Science},
    volume = {16},
    number = {1},
    pages = {015107},
    year = {2006},
    publisher={AIP Publishing},
    doi = {10.1063/1.2148388},
    url = {https://doi.org/10.1063/1.2148388}
}

@article{SetSA2008,
  title={Clustered chimera states in delay-coupled oscillator systems},
  author={Sethia, Gautam C. and Sen, Abhijit and Atay, Fatihcan M.},
  journal={Phys. Rev. Lett.},
  volume={100},
  pages={144102},
  year={2008},
  publisher={APS},
  doi = {10.1103/PhysRevLett.100.144102},
  url = {https://doi.org/10.1103/PhysRevLett.100.144102}
}

@article{LeeROA2011,
    author = {Lee, Wai Shing and Restrepo, Juan G. and Ott, Edward and Antonsen, Thomas M.},
    title = {Dynamics and pattern formation in large systems of spatially-coupled oscillators with finite response times},
    journal = {Chaos: An Interdisciplinary Journal of Nonlinear Science},
    volume = {21},
    number = {2},
    pages = {023122},
    year = {2011},
    publisher={AIP Publishing},
    doi = {10.1063/1.3596697},
    url = {https://doi.org/10.1063/1.3596697}
}

@article{RodPJK2016,
 title = {The Kuramoto model in complex networks},
 author = {Rodrigues, F. A. and Peron, T. K. D. and Ji,  P. and Kurths, J.},
 year = {2016},
 journal = {Phys. Rep.},
 volume = {610},
 pages = {1},
 doi = {10.1016/j.physrep.2015.10.008}
}

\appendix

\paragraph{\textbf{End Matter A: Configuration Dynamics.}} \label{back: 1}

\renewcommand{\theequation}{A\arabic{equation}}
\setcounter{equation}{0}

We consider the configuration vector of phase variables $\boldsymbol{\varphi} = (\varphi_A)$.
The dynamics of the configuration is written as
\begin{equation} \label{eq: config_dynamics}
    \dot{\boldsymbol{\varphi}} = \mathbf{f}(\boldsymbol{\varphi}).
\end{equation}
The components of the phase space flow $\mathbf{f}(\boldsymbol{\varphi})$ are
\begin{align}
    \mathrm{f}_A = \sum_{B \neq A} F^-(\mathbf{x}_{BA},\varphi_{BA}) + \sum_{B \neq A} F^+(\mathbf{x}_{BA},\varphi_{BA}) \label{eq: flow_A}
\end{align}
with displacement $\mathbf{x}_{BA} = \mathbf{x}_B - \mathbf{x}_A$ and relative phase $\varphi_{BA} = \varphi_B - \varphi_A$. The phase coupling $F = F^- + F^+$ is decomposed into reciprocal and antireciprocal parts, which satisfy
\begin{align}
    \mathcal{E} F^- &= - F^- , \label{eq: reciprocal_sym_back_matter} \\ 
    \mathcal{E} F^+ &= F^+, \label{eq: anti-reciprocal_sym_back_matter}
\end{align}
where $\mathcal{E}$ is the exchange operator \Eq \eqref{eq: exchange}. 

We show that the reciprocal and antireciprocal couplings partition the vector field 
\begin{equation} \label{eq: phase_space_flow_end_matter}
    \mathbf{f}(\boldsymbol{\varphi}) = \mathbf{f}^-(\boldsymbol{\varphi}) + \mathbf{f}^+(\boldsymbol{\varphi})
\end{equation}
into a gradient flow $\mathbf{f}^-(\boldsymbol{\varphi})$ and a divergence-free flow $\mathbf{f}^+(\boldsymbol{\varphi})$, linked to a scalar potential $V(\boldsymbol{\varphi})$ and an anti-symmetric matrix potential $\mathbf{W}(\boldsymbol{\varphi})$, respectively.

\paragraph{Scalar potential.}
Reciprocal coupling parts induce the pair coupling potential
\begin{equation} \label{eq: v_pair}
    v(\mathbf{x}_{BA},\varphi_{BA}) = \int^{\varphi_{BA}} F^-(\mathbf{x}_{BA},\theta)\,d\theta ,
\end{equation}
up to a constant that we fix arbitrarily. In contrast to the reciprocal coupling \Eq \eqref{eq: reciprocal_sym_back_matter}, its coupling potential is antireciprocal
\begin{equation} \label{eq: v_pair_sym}
    \mathcal{E} v = v .
\end{equation}
Summing over all coupling potentials $v$ yields a scalar potential given by
\begin{equation} \label{eq: scalar_potential}
    V(\boldsymbol{\varphi}) = \frac{1}{2} \sum_{ \substack{A,B \\ A \neq B} } v(\mathbf{x}_{BA}, \varphi_{BA}) .
\end{equation}
Here, the factor $1/2$ avoids double counting. The partial derivative with respect to $\varphi_A$ gives [compare to \Eq\eqref{eq: flow_A}]
\begin{equation}
    \partial_{\varphi_A} V(\boldsymbol{\varphi}) = -\sum_{B \neq A} F^-(\mathbf{x}_{BA},\varphi_{BA}),
\end{equation}
where we used \Eqs \eqref{eq: v_pair} and \eqref{eq: v_pair_sym}. Therefore, the reciprocal interaction induces a gradient flow in the phase space
\begin{equation} \label{eq: reciprocal_flow}
    \mathbf{f}^-(\boldsymbol{\varphi}) = - \nabla V(\boldsymbol{\varphi}) .
\end{equation}
If $F^+=0$ in \Eq \eqref{eq: flow_A}, the scalar potential \Eq \eqref{eq: scalar_potential} is a Lyapunov function for the dynamics \Eq \eqref{eq: config_dynamics}.

\paragraph{Matrix potential.}
Antireciprocal coupling parts induce the pair coupling potential
\begin{equation} \label{eq: w_pair}
    w(\mathbf{x}_{BA},\varphi_{BA}) = \int^{\varphi_{BA}} F^+(\mathbf{x}_{BA},\theta)\,d\theta
\end{equation}
up to a constant. Unlike antireciprocal coupling \Eq \eqref{eq: anti-reciprocal_sym_back_matter}, its coupling potential is reciprocal
\begin{equation} \label{eq: v_pair_asym}
    \mathcal{E} w = -w .
\end{equation}
The matrix potential is constructed by arranging all coupling potentials $w$ in a matrix
$\mathbf{W}(\boldsymbol{\varphi}) = [w(\mathbf{x}_{BA},\varphi_{BA})]_{A,B}$ with $\mathrm{diag}(\mathbf{W}) = 0$. This matrix reads as
\begin{equation} \label{eq: matrix_potential}
\mathbf{W} =
\begin{pmatrix}
0 & w_{A_2A_1} & \dots & w_{A_NA_1} \\
w_{A_1A_2} & 0 & \ddots & \vdots \\
\vdots & \ddots & \ddots & w_{A_N A_{N-1}} \\
w_{A_1 A_N} & 
\dots & w_{A_{N-1} A_N} & 0
\end{pmatrix} 
\end{equation}
with $w_{BA} = w(\mathbf{x}_{BA},\varphi_{BA})$. The $A$th row of $\mathbf{W}$ contains the potentials that couple $\varphi_A$ to all other phases. The divergence of $\mathbf{W}$ yields [compare to \Eq\eqref{eq: flow_A}]
\begin{align}
(\nabla \cdot \mathbf{W})_A &= \sum_{B} \partial_{\varphi_B} w_{BA} = \sum_{B \neq A} F^+(\mathbf{x}_{BA},\varphi_{BA}). \label{eq:div_AB_def}
\end{align}
Here, we used $w_{BA} = w(\mathbf{x}_{BA},\varphi_{BA})$ and \Eq \eqref{eq: w_pair}. Thus, the antireciprocal part of the phase space flow is given by
\begin{equation} \label{eq: anti_reciprocal_flow}
    \mathbf{f}^+(\boldsymbol{\varphi}) = \nabla \cdot \mathbf{W}(\boldsymbol{\varphi}) .
\end{equation}
Because the coupling potentials $w$ are reciprocal [\Eq\eqref{eq: v_pair_asym}] we have $\mathbf{W} = -\mathbf{W}^T$. The divergence of \Eq \eqref{eq: anti_reciprocal_flow} gives
\begin{align}
\nabla \cdot (\nabla \cdot \mathbf{W}) &= \sum_{A,B} \partial_{\varphi_A}\partial_{\varphi_B} w_{BA} \notag \\
&= \sum_{B < A} \left( \partial_{\varphi_A}\partial_{\varphi_B} w_{BA} - \partial_{\varphi_A}\partial_{\varphi_B} w_{BA} \right) = 0,
\end{align}
where we used $\mathbf{W} = -\mathbf{W}^T$ and the fact that partial derivatives commute.

\paragraph{Phase space flow.}

With \Eqs \eqref{eq: reciprocal_flow} and \eqref{eq: anti_reciprocal_flow}, the vector field \Eq \eqref{eq: phase_space_flow_end_matter} is written as
\begin{equation} \label{eq: config_dyn}
    \mathbf{f}(\boldsymbol{\varphi}) = -\nabla V(\boldsymbol{\varphi}) + \nabla\cdot\mathbf{W}(\boldsymbol{\varphi}) .
\end{equation}
If either component in \Eq \eqref{eq: config_dyn} is absent, the Jacobian $\mathbf{J}$ of the dynamical system is a normal operator $\mathbf{J}^T \mathbf{J}= \mathbf{J} \mathbf{J}^T$, where $(\cdot)^T$ denotes the transpose. The presence of both $V$ and $\mathbf{W}$ characterizes a general nonreciprocal coupling. In this case, the Jacobian might not be normal $\mathbf{J}^T \mathbf{J} \neq \mathbf{J} \mathbf{J}^T$. 
        \begin{figure}
            \centering
            \includegraphics[scale=1]{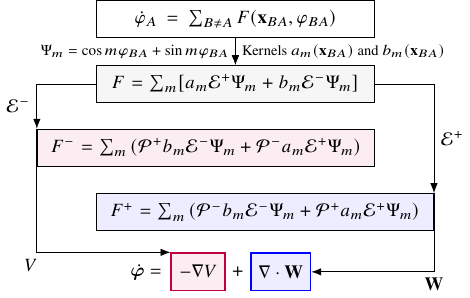}
            \caption{Fourier series factorizes the phase coupling $F$ into spatial kernels $a_m(\mathbf{x}_{BA})$, $b_m(\mathbf{x}_{BA})$ and harmonic modes $\Psi_m(\varphi_{BA})$. Based on the $\mathcal{E}^\pm$ and $\mathcal{P}^\pm$ symmetries [\Eqs \eqref{eq: exchange} and \eqref{eq: postion}], the flow chart shows the contributions to the potentials, $V$ and $\mathbf{W}$ [\Eqs \eqref{eq: scalar_potential} and \eqref{eq: matrix_potential}]. \label{fig: 5}}
        \end{figure}

\paragraph{Fourier series.}

Suppose that $F(\mathbf{x},\psi)$ satisfies the conditions of the Bernstein theorem. Then, its Fourier series is absolutely convergent and has the form \cite{Katznelson}
\begin{equation}
F(\mathbf{x},\psi) = \sum\limits_{m=0}^\infty \left[ a_m(\mathbf{x}) \cos(m \psi)
+ b_m(\mathbf{x}) \sin(m \psi) \right],
\end{equation}
with Fourier coefficients $a_m$ and $b_m$. By using the exchange operators \Eqs \eqref{eq: exchange} and \eqref{eq: postion},
we obtain
\begin{equation}
F^\pm = 
\sum\limits_{m=0}^\infty \left[ \mathcal{P}^\pm a_m \cos(m \varphi_{BA}) 
+\mathcal{P}^\mp b_m \sin(m \varphi_{BA}) \right] ,
\end{equation}
where $a_m$ and $b_m$ are functions of $\mathbf{x}_{BA}$. Thus, the scalar $V$ and matrix $\mathbf{W}$ potentials [\Eqs \eqref{eq: scalar_potential} and \eqref{eq: matrix_potential}]
can be expressed as sums of factorized terms
depending on $\mathbf{x}_{BA}$ and $\varphi_{BA}$; see \Fig \ref{fig: 5}.

\paragraph{\textbf{End Matter B: Linear Stability of Wave Patterns.}} \label{back: 2}
\renewcommand{\theequation}{B\arabic{equation}}
\setcounter{equation}{0}
We consider an arbitrary regular Bravais lattice 
\begin{equation}
    \Lambda = \{ \mathbf{A}\mathbf{m} : \mathbf{m}\in\mathbb{Z}^n \},
\end{equation}
where $n$ linearly independent basis vectors $\mathbf{a}_i$ define the lattice through the matrix $\mathbf{A} = \left[ \mathbf{a}_1 \dots \mathbf{a}_n\right]$. Inspired by Meng et al, \cite{Meng.Golestanian2021}, we study a scalar phase field defined by $\Psi(t,\mathbf{x=\mathbf{x}_A})=\varphi_A(t)$, where $\varphi_A$ denotes the phase at the site $\mathbf{x}_A \in \Lambda$. Its dynamics is given by the discrete lattice sum model 
\begin{equation} \label{eq: dynamics_dirac_model}
\partial_t \Psi(t, \mathbf{x}) =  
\sum_{\mathbf{x}' \in \Lambda'} F[\mathbf{x}',\Psi(t, \mathbf{x} + \mathbf{x}')-\Psi(t, \mathbf{x})] ,
\end{equation}
where  $\mathbf{x}'=\mathbf{x}_B-\mathbf{x}_A \in \Lambda$ is the displacement between two lattice sites, and $\Lambda' = \Lambda \setminus \{\mathbf{0}\}$ excludes the self coupling. In terms of the phase field $\psi$, the reciprocal and antireciprocal symmetries are written as
\begin{align}
F^-(-\mathbf{x},-\psi) &= -F^-(\mathbf{x},\psi), \label{eq:Fminus_sym} \\
F^+(-\mathbf{x},-\psi) &= F^+(\mathbf{x},\psi). \label{eq:Fplus_sym} 
\end{align}
Differentiating with respect to $\psi$ yields
\begin{align}
\label{eq:Fminus_deriv_sym}
\partial_\psi F^-(-\mathbf{x},-\psi)
&=
\partial_\psi F^-(\mathbf{x},\psi), \\
\label{eq:Fplus_deriv_sym}
\partial_\psi F^+(-\mathbf{x},-\psi)
&=
-\,\partial_\psi F^+(\mathbf{x},\psi).
\end{align}
 
\paragraph{Dispersion relation.}
We consider wave patterns in the phase field $\Psi(t, \mathbf{x}) = \omega(\mathbf{k}) t - \mathbf{k} \cdot \mathbf{x}$ with wave vector $\mathbf{k}$ on the Brillouin zone of the reciprocal lattice. The dispersion relation $\omega(\mathbf{k})=\partial_t \Psi$ follows from \Eq \eqref{eq: dynamics_dirac_model} and reads
\begin{align} \label{eq: dispersion_dirac}
    \omega(\mathbf{k}) &= \sum_{\mathbf{x}' \in \Lambda' } F^-(\mathbf{x}', -\mathbf{k} \cdot \mathbf{x}') + \sum_{\mathbf{x}' \in \Lambda' } F^+(\mathbf{x}', -\mathbf{k} \cdot \mathbf{x}') \notag \\
    &= \sum_{\mathbf{x}' \in \Lambda' } F^+(\mathbf{x}', -\mathbf{k} \cdot \mathbf{x}').
\end{align}
Here, the reciprocal coupling \Eq \eqref{eq:Fminus_sym} results in pair-wise cancelation between contributions from the sites $\mathbf{x}$ and $-\mathbf{x}$, leaving only the antireciprocal coupling.

\paragraph{Linear growth rate.}
The linear stability of these patterns is examined by considering the co-rotating phase field $\bar{\Psi}(t,\mathbf{x}) = \Psi(t,\mathbf{x}) - \omega(\mathbf{k})t$. Its dynamics is given by
\begin{equation} \label{eq: co-phase-field}
\partial_t \bar{\Psi}(t,\mathbf{x}) = - \omega(\mathbf{k}) + \sum_{\mathbf{x}' \in \Lambda'} F[\mathbf{x}', \bar{\Psi}(t, \mathbf{x} + \mathbf{x}') - \bar{\Psi}(t, \mathbf{x}) ].
\end{equation}
In this frame of reference, the wave $\bar{\Psi} = -\mathbf{k} \cdot\mathbf{x}$ is a fixed point of \Eq \eqref{eq: co-phase-field}. 

We consider a perturbation $\delta(t,\mathbf{x})$ defined by $\bar{\Psi} = -\mathbf{k} \cdot\mathbf{x} + \delta$, where $\delta = A e^{\lambda t} e^{-i\mathbf{q}\cdot \mathbf{x}}$ with $|A|\ll 1$ and a wave vector $\mathbf{q}$ in the Brillouin zone. 
The complex number $\lambda = \lambda_- + i\lambda_+$ describes the growth rate and frequency of $\delta$. Through the linearization of \Eq \eqref{eq: co-phase-field}, we obtain
\begin{align} \label{eq: dirac_growth_rate_split}
    \lambda(\mathbf{k},\mathbf{q}) &= \sum_{\mathbf{x}' \in \Lambda'}  \partial_\psi F^-(\mathbf{x}',\psi)|_{\psi = -\mathbf{k}\cdot\mathbf{x}'}  [\cos(\mathbf{q}\cdot\mathbf{x}')-1] \notag \\
    &+ \sum_{\mathbf{x}' \in \Lambda'}\partial_\psi F^+(\mathbf{x}',\psi)|_{\psi = -\mathbf{k}\cdot\mathbf{x}'}  [\cos(\mathbf{q}\cdot\mathbf{x}')-1] \notag \\
    &-i \sum_{\mathbf{x}' \in \Lambda'} \partial_\psi F^-(\mathbf{x}',\psi)|_{\psi = -\mathbf{k}\cdot\mathbf{x}'}  \sin(\mathbf{q}\cdot\mathbf{x}') \notag \\
    &-i \sum_{\mathbf{x}' \in \Lambda'} \partial_\psi F^+(\mathbf{x}',\psi)|_{\psi = -\mathbf{k}\cdot\mathbf{x}'}  \sin(\mathbf{q}\cdot\mathbf{x}').
\end{align}
Antisymmetric terms in \Eq \eqref{eq: dirac_growth_rate_split} cancel pairwise between contributions from the sites $\mathbf{x}$ and $-\mathbf{x}$. Because $\partial_\psi F^+$ is antisymmetric [\Eq \eqref{eq:Fplus_deriv_sym}] and $\cos(\mathbf{q}\cdot\mathbf{x})-1$ is symmetric, the real part of \Eq \eqref{eq: dirac_growth_rate_split} reads
\begin{equation}
\label{eq:lambda_minus}
\lambda_-
=
\sum_{\mathbf{x}'\in\Lambda'}
\partial_\psi F^-(\mathbf{x}',\psi)|_{\psi = -\mathbf{k}\cdot\mathbf{x}'} 
\left[\cos(\mathbf{q}\cdot\mathbf{x}')-1\right].
\end{equation}
On the other hand, since $\partial_\psi F^-$ is symmetric [\Eq \eqref{eq:Fminus_deriv_sym}] and $\sin(\mathbf{q}\cdot\mathbf{x})$ is antisymmetric, the imaginary part of \Eq \eqref{eq: dirac_growth_rate_split} is given by
\begin{equation}
\label{eq:lambda_plus}
\lambda_+
=
-
\sum_{\mathbf{x}'\in\Lambda'}
\partial_\psi F^+(\mathbf{x}',\psi)|_{\psi = -\mathbf{k}\cdot\mathbf{x}'} 
\sin(\mathbf{q}\cdot\mathbf{x}').
\end{equation}
In the SM \cite{supplemental}, we describe how the dispersion relation \Eq \eqref{eq: dispersion_dirac} and complex growth rate \Eq \eqref{eq: dirac_growth_rate_split} can be efficiently evaluated using Fourier transforms.

\end{document}